 \documentclass[twocolumn]{aastex631}

\shorttitle{Metamorphic nova V612 Sct}
\shortauthors{M. Kato and I. Hachisu}

\begin{document}

\title{Metamorphic Novae III. V612 Sct -- from a Static Evolution to Wind
Evolution through a Violent Relaxation Process
}


\author[0000-0002-8522-8033]{Mariko Kato}
\affil{Department of Astronomy, Keio University,
Hiyoshi, Kouhoku-ku, Yokohama 223-8521, Japan}
\email{mariko.kato@hc.st.keio.ac.jp}

\author[0000-0002-0884-7404]{Izumi Hachisu}
\affil{Department of Earth Science and Astronomy,
College of Arts and Sciences, The University of Tokyo,
3-8-1 Komaba, Meguro-ku, Tokyo 153-8902, Japan}




.


\begin{abstract}
We identified the slow nova V612 Sct to be a new member of the metamorphic
novae, in addition to HR Del, V723 Cas, V5558 Sgr, Gaia22alz, and V1405 Cas, 
from their similarities in the light curve and spectral evolution.  
V612 Sct shows common properties among the other metamorphic novae. 
The wind mass loss begins in the mid rising phase, followed by
a large amplitude ($\Delta V\sim 2$ mag) optical variation around
$M_V\sim -5.5$, toward a final smooth decline.  In the multi-peak phase, 
a constant $B-V$ color evolution suggests a free-free emission spectrum,
and an anti-correlation between the optical brightness and wind velocity
indicates a shock formation after each optical peak. 
The timescale of these large amplitude variations suggests 
the violent relaxation process as a dynamical phenomenon related 
to the free-fall time of a redgiant size envelope.
\end{abstract}






\section{Introduction}
\label{sec_introduction}

\begin{figure}
\epsscale{1.15}
\plotone{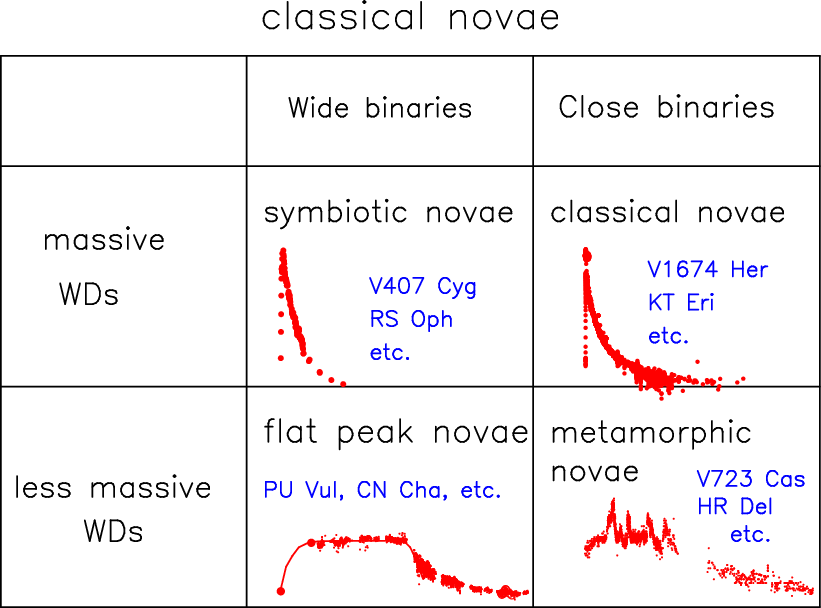}
\caption{ 
Classification of metamorphic novae in their light curve shape and binary
nature. 
A metamorphic nova occurs on a low mass WD in a close binary.
In massive WDs, a strong optically-thick wind mass-loss \citep{kat94h} 
occurs and makes a rapid optical decline independently of the wide
or close binary type.  Some less massive WDs show a long lasting
flat peak with  
no indication of massive winds (no P Cygni profiles) in the rising 
phase followed by a very long (longer than a few years) flat peak.
Metamorphic novae show a hybrid evolution of flat peak novae and
classical novae on a massive WD, that is, start a hydrostatic
evolution (no indication of massive winds)
in the rising phase and then metamorphose to a wind evolution through
a violent multi-peak episode.
This classification is taken from \citet{kat26gaia22alz}. 
}\label{category}
\end{figure}

Classical novae show a wide variety of their light curve shapes and
spectral evolutions.  Recently, \citet{kat26gaia22alz} proposed a new
class of ``metamorphic novae'' based on their light curve shapes
and spectral properties as illustrated in Figure \ref{category}.
In the present paper, we examine the various properties of a new comer
V612 Sct and clarify it to be a member of the metamorphic nova class.
Our scientific goal is to establish the metamorphic nova class as a
significant part of classical novae.  Therefore, we try to identify
a new member of this class, one by one.

A nova is a thermonuclear runaway event that occurs on a mass-accreting
white dwarf (WD) in a binary \citep[e.g.,][]{spa78, sio79, nar80,
ibe82, pri95, taj15sn}.  The hydrogen-rich envelope on the WD largely
expands and brightens to start a nova outburst. 
Massive winds emerge from the WD photosphere and most of the envelope mass
is blown in the winds.  \citet{kat94h} showed that the winds are
accelerated inside of the photosphere where the opacity increases outward
owing to prominent Fe peak at $\log T$ (K) $\sim 5.2$. 
Thus, the optically thick winds occurs as early as when  
the WD photosphere expands to $R_{\rm ph} \sim $ 0.06-0.1 $R_\sun$ and 
the photospheric temperature decreases to $\log T_{\rm ph} $ (K)=5.2-5.5
depending on the WD mass, the absolute brightness of which is as faint as
$M_V\sim +1$ mag. 

Nova spectra show rich P Cygni profiles, indicating massive winds, not only
in the decay phase but also in the pre-maximum phase \citep{ayd20ci, ayd24}. 
The starting point of the optically thick winds is predicted by 
\citet{kat94h} as noted above, which is recently confirmed
by \citet{hac25kv1674her2} in the light curve analysis of V1674 Her 
that shows $> 10$ mag pre-maximum rising \citep{qui24}. 
The optically thick winds started as early as at $M_V \sim +1$, that is,
$V\sim 17$ for the distance modulus in the $V$ band of $(m-M)_V\sim 16$. 


On the other hand, there are exceptionally slow novae in which 
no massive winds occur. 
The very slow novae PU Vul and CN Cha show a flat peak lasting 
several years \citep[see Figure 1 of][]{kat23,kat26gaia22alz}.
Their spectra show no P Cygni profiles \citep[see, e.g.,][for PU Vul]{kan91}, 
being different from typical classical novae.  The flat peak shape of the
light curves has been theoretically explained by the absence of no strong
winds. In less massive WDs ($\lesssim 0.6~M_\sun$), the radiation-pressure
gradients are not strong enough to accelerate winds
and nova evolves almost hydrostatically 
\citep{kat11, kat12, kat23, kat26gaia22alz}.

The metamorphic novae shows hybrid properties of typical classical novae and 
flat peak novae (see Figure \ref{category}). 
In the rising phase these novae show no indication of 
mass loss until the envelope expands to a giant size. 
After the optical peak, they show P Cygni profiles in their spectra and 
they evolve similarly to typical classical novae. 
The starting point of wind mass loss is much later than typical classical
novae \citep[i.e. about $M_V \sim -3$,][]{kat26gaia22alz}.


\begin{deluxetable*}{llllllllll}
\tabletypesize{\scriptsize}
\tablecaption{Properties of metamorphic novae 
\label{table_novae}}
\tablehead{\colhead{Object} &
\colhead{Outburst}&
\colhead{$(m-M)_V$}&
\colhead{$E(B-V)$}&
\colhead{$d$} &
\colhead{$M_{\rm WD}$} &
\colhead{$P_{\rm orb}$} &
\colhead{reference\tablenotemark{a}} \\
\colhead{ }&
\colhead{year} &
\colhead{ }&
\colhead{ }&
\colhead{(kpc)} &
\colhead{($M_\sun$)}&
\colhead{(day)}
}
\startdata
Gaia22alz   & 2022 & 17.35 & 0.9 & 8.15 &$\sim 0.6$ & 1.437 & 1\\
V723 Cas & 1995 & 14.0  & 0.35 & 3.85  &$\sim 0.6$  & 0.693 &2\\
HR Del    & 1967 & 10.4 & 0.15   & 0.97 & $\sim 0.6$  & 0.214 &2\\
V5558 Sgr & 2007 & 13.9 & 0.7 & 2.2 &$\sim 0.6$  & 0.186 &3\\
V1405 Cas & 2021 & 12.7 & 0.5 & 1.7  & $\sim 0.6$  & 0.188 & 4\\
V612 Sct & 2017 & 16.1 & 0.58 &7.2  & $\sim 0.6$  & unknown\tablenotemark{b}& Section \ref{sec_distancemodulus}\\
\enddata
\tablenotetext{a}{references for distance moduli 1:\citet{kat26gaia22alz}
2:\citet{hac15k}, 3:\citet{hac16k}, 4:\citet{kat27v1405cas}
}
\tablenotetext{b}{Binary period is unknown but supposed to be a close binary.
See Section \ref{sec_comparnion}}
\end{deluxetable*}

\begin{figure}
\epsscale{1.05}
\plotone{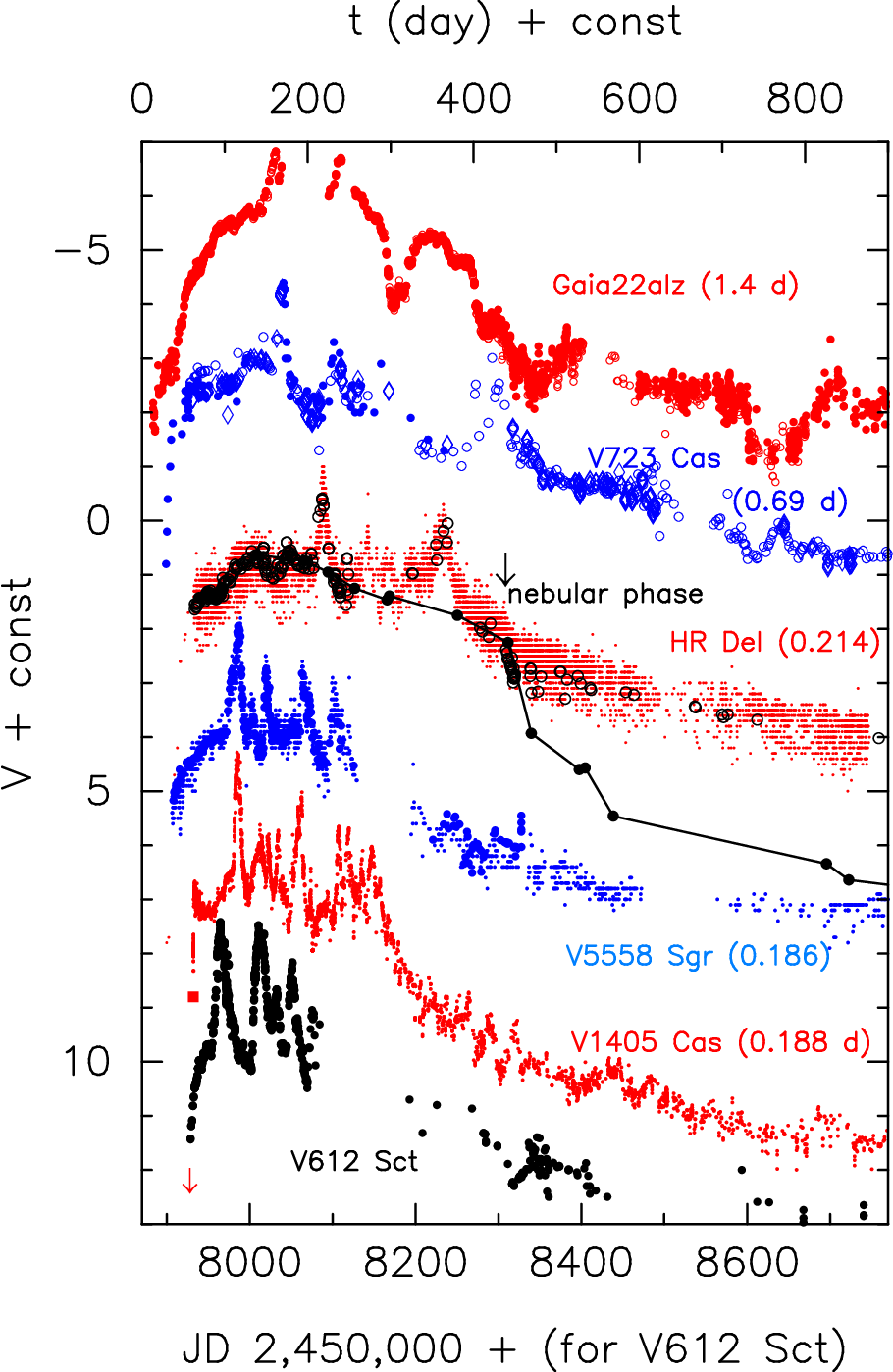}
\caption{
Comparison of the $V$ light curves among six metamorphic novae,
Gaia22alz, V723 Cas, HR Del, V5558 Sgr, 
V1405 Cas, and V612 Sct.  The same as Figure 2 of
\citet{kat27v1405cas}, but V612 Sct is added in the lowest portion. 
They are aligned in the order of orbital period. 
The data are the same as those in \citet{kat27v1405cas} 
except V612 Sct, the data of which are taken from AAVSO.
The filled black circles connected by black lines indicate 
continuum-only light curve of HR Del \citep{dre77}.  
}\label{6novae}
\end{figure}

\citet{kat26gaia22alz} showed a strong similarity in their light curves
of the slow novae HR Del, V723 Cas, V5558 Sgr, and Gaia22alz
as shown in Figure \ref{6novae}, and  dubbed them ``metamorphic novae.''  
They summarized the properties of metamorphic novae as follows.

\begin{itemize}
\item[(1)] Strong similarity in the optical $V$ light curves:
After a smooth rising, it shows a large amplitude variation phase of 
$\Delta V \sim $2 mag around the mean level of $M_V\sim -5.5$ mag 
that lasts a few hundred days.
\item[(2)] Strong similarity in the spectral evolution:
the spectra show no indication of strong wind mass loss in the rising phase 
while the spectra reveal strong wind mass loss in the decay phase 
with P Cygni profiles similar to those of classical novae.
\item[(3)] The orbital period is shorter than a few days.
\item[(4)] The WD mass is as low as $\sim 0.6~M_\sun$.
\end{itemize}

\noindent
In this series of papers, we have studied (I) Gaia22alz \citep{kat26gaia22alz}
and (II) V1405 Cas \citep{kat27v1405cas}. 
In the present paper, we show that V612 Sct has many similar properties 
among the other metamorphic novae. 






 \citet{kat11drag} presented an explanation for the physical mechanism
of metamorphic nova transition.  
In a less massive WD of $M_{\rm WD} \lesssim 0.6 ~M_\sun$,  
the nova outburst begins in a way of hydrostatic expansion. 
The WD envelope expands to a giant star size.
When no mass loss occurs, the nova develops a long-lasting flat peak that 
looks like a F-type supergiant because it keeps a giant star size  
for a long time
. The light curves of flat peak novae, 
such as PU Vul and CN Cha, have been explained by a long timescale
static evolution \citep{kat11,kat12,kat23,kat26gaia22alz}. 
They are wide binaries and their nova envelopes do not reach 
their companion orbits even at maximum expansion 
($\sim 100~R_\sun$ for PU Vul).

A metamorphic nova occurs on a low mass WD and in a close binary   
(Figure \ref{category}).
In a metamorphic nova, a hydrogen-rich envelope of the WD
expands almost hydrostatically and engulfs its companion star.  
The envelope is violently disturbed by the companion motion. 
As the companion star revolves many times in the envelope,
a local disturbance gradually develops over the entire region of 
the envelope. 
Finally large perturbations by the companion motion and gravity 
derive a large structure change in the WD envelope.  
The envelope changes, from an almost hydrostatic structure
in the rising phase, to a steady-state wind structure in the later phase,
through the violent relaxation process\footnote{Violent relaxation
is a concept introduced by \citet{lyn67},
primarily in the study of elliptical galaxies. It describes a process that
occurs when a self-gravitating system is significantly perturbed from
equilibrium. During this process, the system undergoes large oscillations,
which lead to a redistribution of energy among its constituent stars or
particles.},  
which corresponds to a large amplitude ($\Delta V\sim 2$ mag)
multi-peak variation phase \citep{kat11drag} as shown in Figure \ref{6novae}.

\citet{kat26gaia22alz} studied the spectral evolution in the rising phase 
of the metamorphic nova Gaia22alz and showed that the rising phase 
can be well approximated by the hydrostatic expansion. 
The spectral evolution shows that the wind mass loss started late, in the 
mid rising phase. This late start of winds (at $M_V\sim -3$ in metamorphic
novae versus at $M_V\sim +1$ in typical classical novae,
see Section \ref{sec_MLstart} for detail) is one of the differences between 
metamorphic novae and typical classical novae.

\citet{kat27v1405cas} examined the spectral evolution of V1405 Cas 
in the multi-peak phase and clarified that the mass ejection mechanism
is consistent with the optically thick winds throughout the multi-peak phase. 
This wind property is the same as that for typical classical novae. 

To summarize, the metamorphic novae show properties similar to the flat peak
novae in the rising phase whereas to the classical novae in the decay phase.

This paper is organized as follows.  Section \ref{section_v612sct} shows
that V612 Sct satisfies the requirements (1)-(4) of metamorphic novae 
mentioned above.  Therefore, we classify V612 Sct into the metamorphic nova
class.  Section \ref{section_orbital} examines the timescale of 
a large amplitude ($\Delta V\sim 2$ mag) variation in the multi-peak phase.
Discussion and conclusions follow in Sections \ref{section_discussion}
and \ref{section_conclusion}, respectively.


\section{V612 Sct}\label{section_v612sct}


V612 Sct (ASASSN-17hx) was discovered by \citet{sta17kc} with the All Sky 
Automated Survey for SuperNovae (ASASSN) on UT 2017 June 19.41 
($=$HJD 2457923.91) at 14.7 mag. In the present paper, we define the origin
of time ($t=0$) as the discovery time.  This object is well studied
in the IR and optical wavelength \citep[e.g.,][]{ros18,cho19,rud24,ach26}. 

Table \ref{table_novae} lists the main properties of metamorphic novae, 
including V612 Sct, i.e., the object
name, outburst year, distance modulus in the $V$ band $(m-M)_V$,
extinction $E(B-V)$, distance $d$, estimated WD mass $M_{\rm WD}$,
binary nature, orbital period $P_{\rm orb}$,
and their references for the distance modulus.

\citet{cho19} estimated the WD mass to be $0.65 \pm 0.02~M_\sun$ from 
the mean of the maximum $M_V$ value obtained with various Maximum Magnitude
versus Rate of Decline Relation (MMRD) of classical novae
and $B_{\rm max}$-$M_{\rm WD}$ relation \citep{liv92}.
\citet{schaefer25} cited 0.55 $M_\sun$ for the V612 Sct WD mass.
\citet{rud24} analyzed optical/IR spectra on day 1593 
and showed the presence of hot and luminous photosphere
($T \sim 2.6 \times 10^5$ K, 
and $L\sim 1\times 10^4~L_\sun$). This luminosity is consistent with 
that of $\sim 0.6~M_\sun$ WD \citep{kat94h}.

\subsection{Distance and reddening}
\label{sec_distancemodulus}

\begin{figure}
\epsscale{1.15}
\plotone{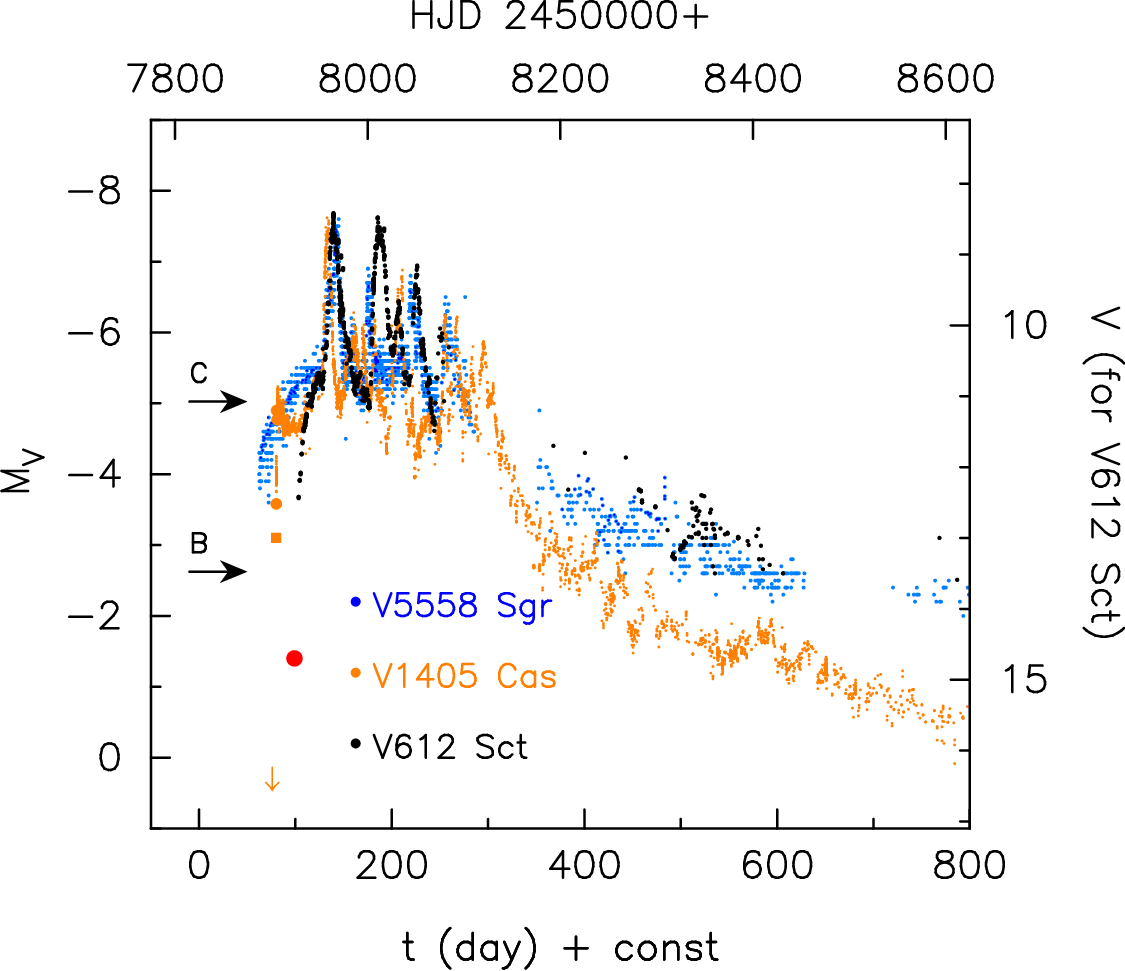}
\caption{ 
Comparison of the $V$/visual light curves among V5558 Sgr, V1405 Cas,
and V612 Sct.  We try to overlap the V612 Sct light curve to those of 
V5558 Sgr and V1405 Cas as much/long as possible when we change 
$(m-M)_V$ of V612 Sct from 15.0 to 17.0 by 0.1 mag step.
We find the best value of $(m-M)_V=16.1$ by eye and adopt it. 
 Horizontal shift is arbitrarily. 
}\label{overlapp}
\end{figure}


Figure \ref{overlapp} shows the light curve of V1405 Cas and V5558 Sgr 
in the absolute $V$ magnitude $M_V$. The absolute magnitude of V1405 Cas 
are determined by comparing with the theoretical light curve 
\citep{kat27v1405cas}. 
To determine the absolute magnitude of V612 Sct, we try to overlap 
the $V$ light curve to those of 
V5558 Sgr and V1405 Cas as much as possible, changing
$(m-M)_V$ of V612 Sct from 15.0 to 17.0 by 0.1 mag step.
We find the best value of $(m-M)_V=16.1$ by eye. 



\citet{schaefer25} obtained the distance to V612 Sct to be 8.06 
(7.33-8.81) kpc.   Gaia DR3 parallax is $0.252 \pm 0.571$ milliarcsec (mas),
which gives the distance of $d_{\rm geometric}=$6.4 (3.7-8.6) kpc 
and $d_{\rm photogeometric}=$7.4 (5.0-10.3) kpc \citep{bai21rf}. 
The geometric mean of these three distances is
$d=$7.2 (5.0-9.2) kpc.  Here, we adopt this distance of 
$d=7.2_{-2.2}^{+2.0}$ kpc.

\citet{cho19} obtained the color excess $E(B-V)=0.755$ as a mean value 
of the color excesses obtained with various methods. 
They also obtained the distance of 3.5 kpc to the nova. 
\citet{mas20} derived  $E(B-V)=0.71 \pm 0.02$ from interstellar 
absorption profile and distance of $\sim 7.6$ kpc from Galactic 
rotation curve and \ion{Na}{1} and \ion{Ca}{2} absorptions.

\begin{figure}
\plotone{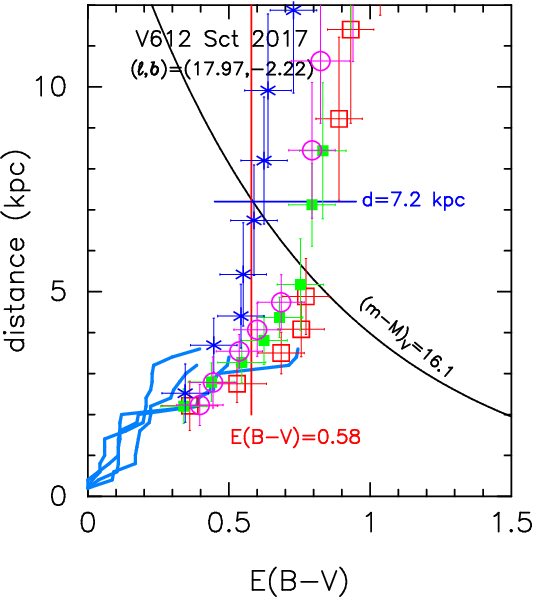}
\caption{
The distance-reddening relations toward V612 Sct,
$(\ell, b)=(17\fdg972492, -2\fdg224410)$.
The four distance-reddening relations
(thick cyan-blue lines) is taken from \citet{chen19hu}, 
which correspond to four nearby directions toward the nova, i.e.,
$(\ell, b)= (17\fdg95, -2\fdg25)$, $(17\fdg95, -2\fdg15)$,
$(18\fdg05, -2\fdg25)$, and $(18\fdg05, -2\fdg15)$.
The unfilled red squares, filled green squares, blue asterisks,
and unfilled magenta circles, each with error bars,
represent the four nearby relations given by \citet{mar06}.
The black lines denotes the relation of Equation
(\ref{distance_modulus_extinction}) together with $(m-M)_{V,\rm nova}=16.1$,
which crosses the distance of $d=7.2$ kpc (blue line) at the
reddening of $E(B-V)=0.58$ (red line).
\label{distance_reddening_v612sct}}
\end{figure}

Figure \ref{distance_reddening_v612sct} shows various 
distance-reddening relations toward V612 Sct.
The distance modulus in the $V$ band toward a nova of 
$(m-M)_{V, \rm nova}=16.1$, distance $d$, and extinction $E(B-V)$
should satisfy

\begin{equation}
(m-M)_{V, \rm nova} = 5 \log \left( {d \over {\rm 10~pc}} \right) 
+ 3.1 E(B-V).
\label{distance_modulus_extinction}
\end{equation}

From the crossing point we obtain $E(B-V)=0.58$ and $d=7.2$ kpc. 
 We tabulated these values in Table \ref{table_novae}.

\subsection{Companion star} \label{sec_comparnion}


The orbital period of V612 Sct is unknown. 
The possible progenitor is the Gaia Source ID 4104113350446549888, 
located 0.58 arcsec from the position of V612 Sct. Its brightness is 
G=19.19 mag. 
Here we assume the G magnitude is similar to V magnitude, we obtain 
$V \sim 19.2$.  With the distant modulus $(m-M)_V=16.1$ we obtain
$M_V\sim 3.1$. It is much fainter than 
$M_V\sim 2.3$ of HR Del ($P_{\rm orb}=0.214$ day), 
although HR Del has not yet reached the 
quiescent brightness \citep{kat26gaia22alz}, and  
$M_V=1.0$ of Gaia22alz \citep[$P_{\rm orb}=1.437$ day; ][]{kat26gaia22alz}.  
For V1405 Cas ($P_{\rm orb}=0.188$ day),
the quiescent magnitude is estimated to be $M_V \sim 2.66$ with 
$G=15.36$ and $(m-M)_V=12.7$ \citep{kat27v1405cas}.  
Thus, we may conclude that V612 Sct is a close binary,
the orbital period of which could be as small as or smaller than that of
V1405 Cas, i.e., 0.188 day.

\subsection{When does the wind mass loss start?}
\label{sec_MLstart}

 Figure \ref{overlapp} shows light curves of three metamorphic nova 
V5558 Sgr, V1405 Cas, and V612 Sct in the absolute magnitude $M_V$. 
These novae show a very similar variation with an amplitude of
$\Delta V \sim 2$ around the mean level of $M_V\sim -5.5$ mag.  
A strong wind mass loss occurs in this large amplitude multi-peak phase. 
The epoch B ($M_V\approx -2.6$) and epoch C ($M_V\approx -5.0$)
are the stages corresponding to 
the temperature of $\log T_{\rm ph}$(K)=4.48 and 4.0 in the theoretical 
model for Gaia22alz calculated by \citet{kat26gaia22alz}, respectively. 

For Gaia22alz, \citet{kat26gaia22alz} examined the spectral evolution 
presented by \citet{ayd23} and pointed out that 
the H$\beta$ line profile does not show absorption trough at epoch B, 
but does show at epoch C, i.e., the wind mass loss started between 
these two stages. 
In their model analysis, the companion star is engulfed by the extending 
envelope at the epoch shortly after point B. 
This is consistent with the metamorphic assumption that the companion 
motion disturb the envelope structure and triggers the metamorphic transition.

V1405 Cas shows a very fast rising phase. 
\citet{tag23} reported spectra taken in the very early phase 
from 8.99 hr to 81.9 hr from the discovery.  All of them show 
an absorption trough in H$\beta$ and \ion{He}{1} lines. 
Thus, the wind mass loss had already occurred at $t=8.99$ hr of 
the first spectrum, which correspond to $V=$8.5 ($M_V=-4.2$). 
This epoch is between stage B ($M_V\approx -2.6$)
and stage C ($M_V\approx -5.0$). 
The companion is engulfed at $M_V=-1.0$, which is much 
earlier than Gaia22alz \citep[for detail see ][]{kat27v1405cas} 
because the orbital period of V1405 Cas is much shorter 
than Gaia22alz, as listed in Table \ref{table_novae}.  


The spectral evolution of V612 Sct is obtained by \citet{cho19}. 
Also \citet{ach26} collected publicly available optical spectra from 
the Astronomical Ring for Access to Spectroscopy \citep[ARAS;][]{tey19}. 
The H$\alpha$ and H$\beta$ line profiles exhibit very weak 
blue-shifted velocities in the early rising phase. 
\citet{ach26} reported the blue-shifted absorption trough velocity 
of $\sim -750$ km s$^{-1}$ (between days 10 and 14), 
$\sim -500$ km s$^{-1}$ (day 15), and $\sim -300$ km s$^{-1}$ (day 35-39). 
The early absorption trough is very shallow,  
although the resolution is low ($R < 1000$) (see their Figure A.15).
It seems that they are unstable because they repeat appearance/disappearance. 
We regard that the wind mass loss began in these periods or shortly before. 
The optical $V$ magnitude is $V \sim 11.4$ on day 10, 
which corresponds to $M_V=-4.7$ for $(m-M)_V=16.1$.
Thus, the wind probably started between epoch B and C, 
similar to the two metamorphic novae, Gaia22alz and V1405 Cas. 

Note that this epoch is much later than in classical novae 
\citep[e.g.][]{kat94h,kat25v1674her}. 
In the very fast classical nova V1674 Her, the wind mass loss 
(optically thick winds) started as early as at $V = 17.5$, 
which correspond to $M_V=1.2$ for $(m-M)_V=16.3$ \citep{hac25kv1674her2}.
In such a classical nova, 
optically thick winds are accelerated owing to the Fe opacity peak 
at $\log T$ (K) $\sim 5.2$.  Wind mass loss begins when the photospheric
temperature decreases and approaches this value, that is, when the 
brightness becomes brighter than $M_V = 1.2$. 
In the metamorphic novae, the optically thick winds are not accelerated 
at the stage of $\log T$ (K) $\sim 5.2$ and stays at quasi-hydrostatic 
balance (evolution) until the envelope expands to engulf the companion.  
Therefore, the later start of wind is one of the key properties of 
metamorphic novae that demarcate typical classical novae
\citep{kat26gaia22alz}.

\subsection{Color evolution}
         \label{sec_color}

\citet{cho19} presented the color evolution in the first 140 days.  
While their $V-R$ and $R-I$ colors show a periodic change corresponding to
the $V$ brightness variation, their $B-V$ color is almost constant
at $B-V\approx 0.68$.  
\citet{mas20} shows constant $B-V\sim 0.75$ during days 18-130 with 
temporal increases up to 1.1 for the first and second optical peaks. In 
the later phase (days 280-460) their $B-V$ color is almost constant
at 0.5-0.6.

The intrinsic $(B-V)_0$ color of V612 Sct is obtained to be  
$(B-V)_0 \approx 0.1$. 
%
Here, intrinsic $(B-V)_0$ color is calculated by
\begin{equation}
(B-V)_0\equiv (B-V) - E(B-V),
\label{intrinsic_color_definition}
\end{equation}  
where $(B-V)$ is the apparent $B-V$ color and $E(B-V)$ is the reddening, 
and we adopt $E(B-V)=0.58$ in Section \ref{sec_distancemodulus}. 


\citet{kat27v1405cas} pointed out that the trend of $(B-V)_0\approx 0.1$ is 
common among the other metamorphic novae, V723 Cas, HR Del, V5558 Sgr,
and V1405 Cas, and also that the intrinsic colors $(B-V)_0 \sim 0.1$
is a characteristic property of optically thin free-free emission,
the flux of which is $F_\nu \propto \nu^0$, where $\nu$ is the 
frequency.\footnote{$(B-V)_0 = 0.13$ for $F_\nu \propto \nu^0$ (optically thin
free-free emission) and $(B-V)_0 = -0.03$ for $F_\nu \propto \nu^{2/3}$ 
(optically thick free-free emission) are calculated by \citet{hac14k}.}
These authors suggested that this constant color is consistent with 
the properties of optically thick winds in which the wind is accelerated 
deep inside the photosphere.  It should be noted that optically thick winds
are accelerated deep inside the WD photosphere but become optically thin
outside the WD photosphere, where free-free photons are emitted.



\begin{figure*}
\epsscale{1.0}
\plotone{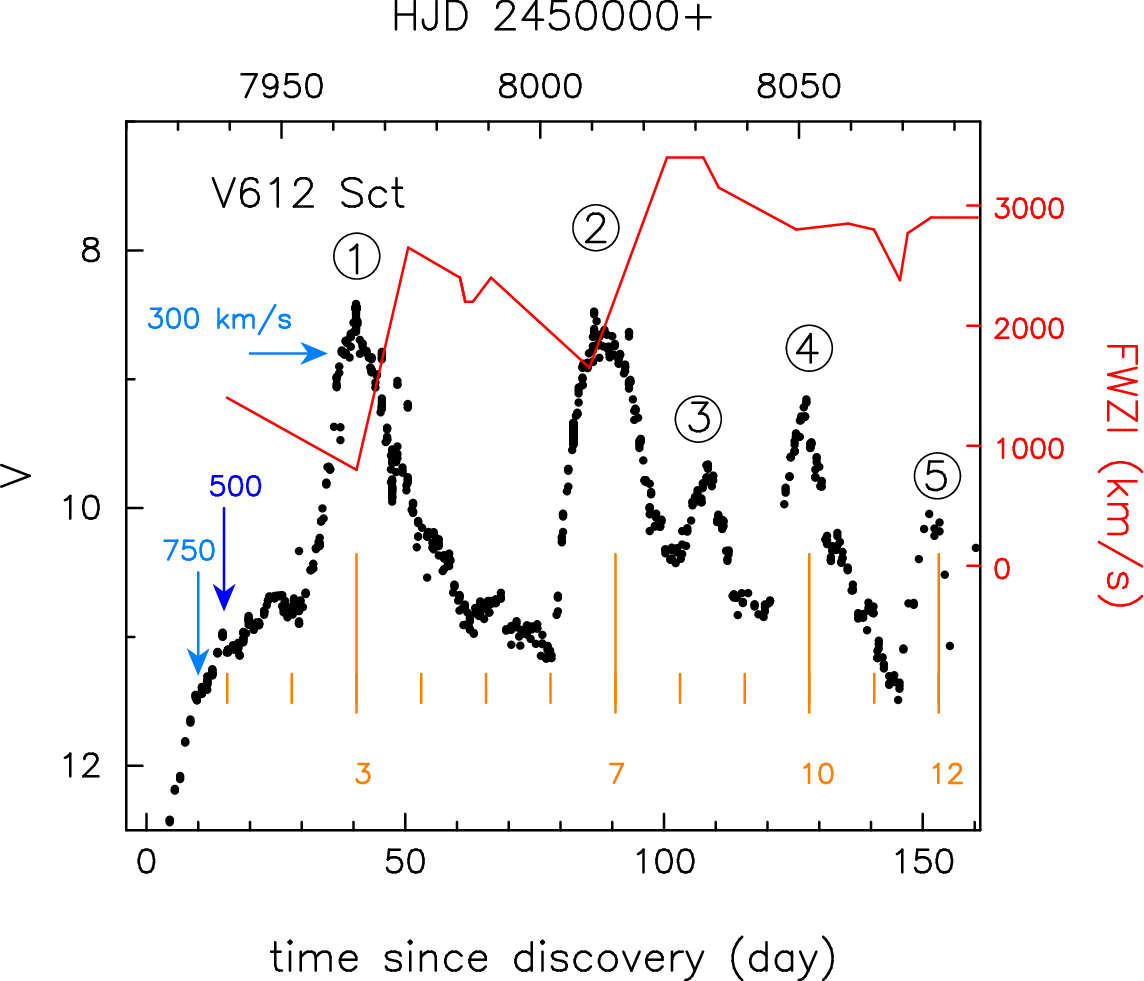}
\caption{
Close up view of the $V$ light curve in the early phase of V612 Sct 
before the solar conjunction. The encircled numbers denote 
the serial number of multi-peaks. The vertical bars indicate 12.5 day span. 
The red solid line is an approximated line of the FWZI data in \citet{cho19}.
The arrows indicate the velocity of P Cygni trough \citep{ach26}. 
%
}\label{light.comment}
\end{figure*}

\subsection{Spectra in the Large Amplitude Variation Phase}

\citet{mas20} compared the VLT/UVES spectra at different epochs in the large 
amplitude variation phase of V612 Sct,
and noted that the spectra at minimum and decline
epochs display flat continua whereas the maximum epoch spectrum displays
a redder continuum. 
This is consistent with our understanding that, in the maximum brightness, 
the envelope largely expand and the photospheric temperature is low
compared with the higher temperatures at minimum and decline epochs
in the metamorphic nova V1405 Cas \citep{kat27v1405cas}.

\subsection{Velocity evolution of Balmer lines}

\citet{cho19} presented the full width at zero intensity (FWZI)
of the H$\alpha$ emission line of V612 Sct, the
tendency of which is illustrated with the red line in Figure 
\ref{light.comment}. The FWZI varies with the $V$ brightness. 
The FWZI deceases before the first and second $V$ peaks. 
Also it shows a small/narrow decrease before the fourth and fifth peaks.  
\citet{cho19} also obtained the H$\alpha$ and H$\beta$ absorption velocities, 
which decrease before the first peak. 
\citet{ach26} noted that the velocity of the absorption trough decreases 
from 750 km~s$^{-1}$ to 300 km~s$^{-1}$ 
toward the first optical peak, as 
indicated in Figure \ref{light.comment}.  

Contrarily to the pre-maximum behavior, the FWZI increases 
around/after the first and second peaks. 
In addition, we see the stepwise increase from 1000 km~s$^{-1}$ to 
3000 km~s$^{-1}$. 

A similar velocity behavior is reported in 
the metamorphic nova V1405 Cas \citep[Figure 5 in ][]{kat27v1405cas}. 
The wind velocity decreases toward the optical peak and increases 
toward the optical minimum.   Gaia22alz also shows that the velocity of
a trough in the H$\beta$ P Cygni profile decreases toward the first
prominent peak \citep[see Figure 3 in][]{ayd23}. 
For V5558 Sgr, \citet{tan11} wrote 
``the radial velocity becomes low at the brightness maximum, 
and becomes high outside the brightness maximum.``
Therefore, the velocity is commonly decreasing before the optical peak,
but increasing after that, including both the metamorphic novae and
typical classical novae. 

\citet{ach26} presented a $-1500$ km~s$^{-1}$ blue-shifted 
H$\alpha$ line wing in the V612 Sct spectra. 
They regarded that the wind velocity is constant from day 
43.7 to day 393.  
They did not mention the variable FWZI obtained by \citet{cho19}
nor the reason for their different values.  It is clear that
the H$\alpha$ wings in the spectra collection of \citet{ach26} 
does not match $-1500$ km~s$^{-1}$, especially for day $< 90$. 
Thus, we do not discuss \citet{ach26}'s ``line wing.''



\subsection{Shock Formation}

When the wind velocity increases with time, the later ejected matter will
catch up with the earlier ejected matter.  This collision makes a shock.  
Although no gamma-ray detection was reported for V612 Sct,
the spectral evolution indicates the shock formation. 
\citet{cho19} obtained two different absorption velocity systems
corresponding to the shock velocity and wind velocity. 
The shock velocity (we regard as the principal system) slowly accelerates 
from $-300$ km s$^{-1}$ to $-500$ km s$^{-1}$ during 160 days and the wind
velocity (the diffuse enhanced system) increases from $-400$ km s$^{-1}$
to $-800$ km s$^{-1}$ \citep[see Figure 3 in ][]{cho19}. 
 
The shock formation is also reported in the metamorphic nova V1405 Cas. 
\citet{kat27v1405cas} examined the spectral evolution in the 
literature and clarified that a shock did not arise in the pre-maximum 
phase but arose after the first prominent optical peak as well as 
after the every optical peak.   
The delayed detection of weak gamma rays and hard X-rays in V1405 Cas,
several days after the optical peak, is consistent with the shock
formation mechanism \citep{hac22shock}.

The shock formation after the optical peak is also common among the
classical novae \citep{hac22shock,hac26kv1674her3}.

\section{Dependency of Light Curve on Orbital Period}
\label{section_orbital}

\begin{figure}
\epsscale{1.2}
\plotone{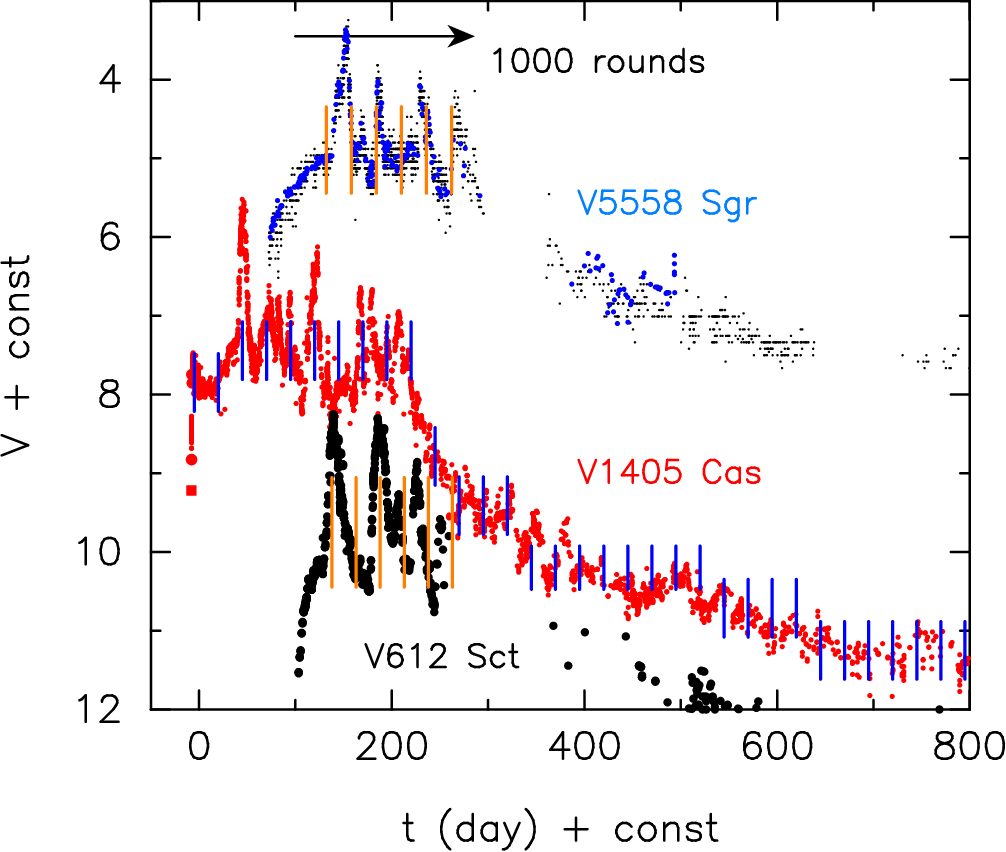}
\caption{ Light curves of V5558 Sgr, V1405 Cas, and 
V612 Sct. The vertical lines shows the 26 day span for 
V5558 Sgr, and 25 day span for V1405 and V612 Sct. 
The arrow indicates the period in which the companion rounds 
its orbit 1000 times ($P_{\rm orb}=0.186$ days). 
}
\label{period}
\end{figure}

\begin{figure}
\epsscale{1.2}
\plotone{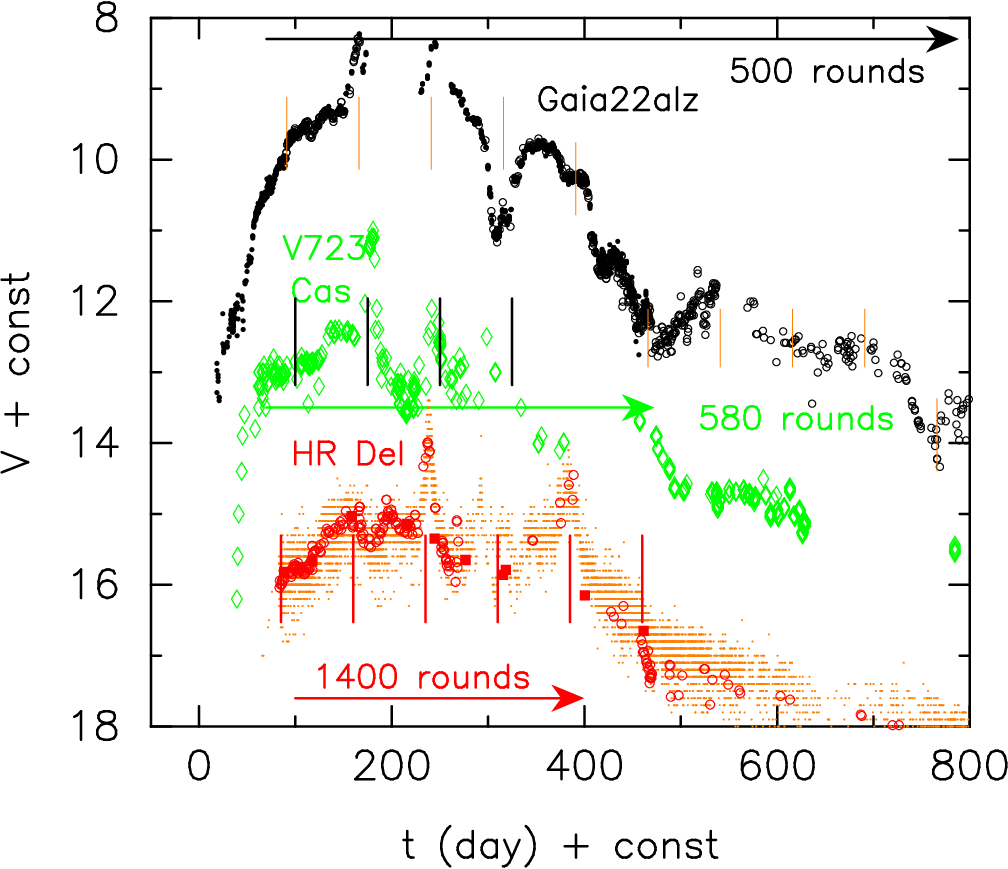}
\caption{
Same as Figure \ref{period}, but for Gaia22alz,  
V723 Cas, and HR Del. The vertical lines denote 75 day span. 
}
\label{period.long}
\end{figure}

\subsection{Large Amplitude Variation Phase}\label{dis_largeamplitude} 

Figure \ref{6novae} depicts the six metamorphic novae 
in the order of decreasing orbital period.
We place V612 Sct at the bottom of the panel because its orbital period 
is unknown but possibly as small as that of V1405 Cas or smaller 
as discussed in Section \ref{sec_comparnion}.
Beside a strong resemblance of the light curve shapes, 
we see the  dependency on the orbital period, as already 
described in \citet{kat27v1405cas}.  We can see that
(1) the timescale between the successive optical peaks becomes shorter 
from the top to bottom, i.e., the smaller the $P_{\rm orb}$, 
the shorter the time that the next bright peak is reached, and that
(2) the violent relaxation (multi-peak) phase ends more quickly for 
a shorter $P_{\rm orb}$, i.e., the relaxation works more effectively 
in a shorter orbital period $P_{\rm orb}$ binary. It is  
because the energy input rate ($=$the amplitude of perturbation) 
is larger in a shorter period binary \citep{kat27v1405cas}.

These properties strongly suggest that the orbital motion of a companion  
is a key mechanism for the metamorphosis.
\citet{kat26gaia22alz} suggest 
that the structure change in the envelope begins from a local 
disturbance caused by the companion motion. The disturbance gradually 
develops and makes a complete change in the whole envelope structure. 
Therefore, it is reasonable that, in a longer $P_{\rm orb}$ binary, 
it takes a more time until the WD envelope metamorphoses
from a static envelope to a complete different envelope of 
steady-state wind. 
 
Before the metamorphic transition, the static envelope 
has the so-called density inversion structure, in which 
the density decreases outward in the inner part of the envelope 
but does not decrease (slightly increase) in the outer part 
of the envelope to keep hydrostatic balance 
\citep[see Figures 3 and 4 in ][]{kat11drag}. 
In other words, a heavy layer exists on top of the envelope,
which works to prohibit the envelope matter from going out. 
The steady mass loss occurs only after this heavy layer 
is expelled somehow.  The companion motion in the envelope supplies
extra energy to remove this heavy layer.
Thus, the static envelope can change to a steady-state wind envelope
only after a substantial part of the outer layer of the envelope is lost
during the violent relaxation (large amplitude variation) phase.

\subsection{Timescale between optical peaks}
\label{sec_timescale}

\citet{kat27v1405cas} showed that the large amplitude  optical variation 
occurs in a dynamical timescale, i.e, each optical peak and minimum occurs 
approximately in 
the free-fall time, which is about
\begin{equation}
\tau_{\rm dyn}\sim {R_{\rm ph} \over \sqrt{{GM_{\rm WD}}\over{R_{\rm ph}}}}=
12.5 {\rm ~day},
\label{dyn_timesale} 
\end{equation}
where we adopt the photospheric radius of 
$R_{\rm ph}=$ 65 $R_\sun$ ($4.5 \times 10^{12}$ cm) 
from our 0.6 $M_\sun$ WD model around $M_V \sim -5.3$ mag. 


Figure \ref{light.comment} shows a close up view of the light curve 
of V612 Sct with 12.5 day span lines. The four large optical peaks 
agree well with the third, seventh, tenth and twelveth lines. Interestingly 
the separation between these four large peaks are $4 \times$, 
$ 3 \times$, and $2\times$ 12.5 day, i.e., the separation shortens 
from 50 day to, 37.5 day, and to 25 day. The last 25 day is twice 
the free-fall time $\tau_{\rm dyb}$, corresponding to one cycle of
up-and-down. 
The separation may not be further shortened.  Unfortunately 
we have no successive data owing to the solar conjunction, 
so that we cannot confirm our expectation. 

Figure \ref{period} shows the light curves of V1405 Cas with 
the 25 day span lines.
The vertical lines well represent the optical peak. 
This good agreement is partly reported by \citet{kat27v1405cas} 
for the early phase ($t< 260$ day) but continue 
beyond the large amplitude phase until day 700. 
This figure also shows V5558 Sgr light curve. The peaks show rough 
agreement with the 26 day span lines. 

Figure \ref{period.long} shows the other three metamorphic novae 
Gaia22alz, V723 Cas, and HR Del. Here, we plot 75 day span 
vertical lines, which is six times the free-fall time $\tau_{\rm dyn}$,
or $3\times25$ day, that is, three cycles of up-and-down. 
As shown in the panel, the 25 day period variation almost 
disappears. Only HR Del shows a shorter variation between 
the lines of 75 day span. 

It is interesting that Gaia22alz seems to change its 
variation period. The first and second 
optical peaks match the second and third vertical orange bars, 
that means the separation is 75 days. 
On the other hand, the three deep minima match the 
fourth, sixth and tenth bar. The durations of these minima 
are $2 \times 75 = 150$ days, and $4 \times 75 = 300$ days. 
Thus, the peak to peak or minimum to minimum period changes longer
and longer. 

To summarize, the three novae with the shorter orbital periods 
(V5558 Sgr, V1405 Cas, and V612 Sct in Figure \ref{period})
show the peak to peak separations roughly in a time scale of 25 day
(or its multiple),
while the other three of longer orbital period novae
(Gaia22alz, V723 Cas, and HR Del in Figure \ref{period.long}) 
indicate a 75 day span (or its multiple). 
These properties are important information for us to understand the
mechanism on how it drives several optical peaks
and how it switches from a violent multiple peaks to the smooth decline.

\section{Discussion}
\label{section_discussion}

\subsection{UV Emission}

After the optical peak of nova outbursts, the wavelength at peak energy flux 
shifts from optical, UV, and to supersoft X-ray because the photospheric
temperature rises with time \citep[e.g., Fig.16 in ][]{kat94h}. 
The UV flux increases in the decay phase after the optical peak, 
and decreases with the supersoft X-ray flux increasing. Thus the UV flux
reaches maximum after the optical peak but before the supersoft X-ray
flux substantially increases.    
Such an energy redistribution has been observed with the UV satellite IUE
in several novae, e.g., V1974 Cyg \citep{sho94,hac05v1974cyg},
PU Vul \citep{kat11,kat12}, GQ Mus \citep{hac08}, and
V838 Her \citep{kat09v838her}).  Note that low mass WDs, such as $\sim0.6$
$M_\sun$, do not emit supersoft X-ray photons because the photospheric
temperature does not increase to high enough to emit much supersoft X-rays 
\citep[Figure 8 in][]{kat26gaia22alz}.


\citet{mas20} reported the Swift UVOT data of V612 Sct
during days 10-150 and days 280-460.  
In the first observed period, the UVW2 flux 
gradually increased by a factor of several during the large amplitude phase
with no clear correlation/anti-correlation with the optical flux. 
In the latter phase, the UV flux is almost constant. 
The low UV fluxes indicate that the nova envelope is still
in a largely expanded phase and the photospheric temperature
has not yet increased to high enough to emit bright UV emission. 
\citet{mas20} aimed to catch the energy redistribution from optical 
to UV wavelength region. 
Unfortunately there is no UV data after day 460.  
We suppose that V612 Sct undergoes a similar evolution to novae cited above
(V1974 Cyg, PU Vul, GQ Mus, and V838 Her). 
The hot component was observed on day 1593 by \citet{rud24} as 
$T \sim 2.6 \times 10^5$ K, and $L\sim 1\times 10^4~L_\sun$.   
The UV flux peak probably occurs between on day 460 and on day 1593.

\section{Conclusion} 
\label{section_conclusion} 

We have analyzed observational properties of the very slow nova V612 Sct 
in the literature, from the metamorphic transition point of view. 
Our results are summarized as follows: \\

\begin{enumerate}
\item V612 Sct shows common properties in the light curve 
  and spectral evolution among the very slow novae
  HR Del, V723 Cas, V5558 Sgr, Gaia22alz, and V1405 Cas. 
  As V612 Sct satisfies the requirements of metamorphic novae (1)-(4)
  in Section \ref{sec_introduction}, 
  we have identified it to be a member of the metamorphic novae. 
\item 
The constant color $(B-V)_0 \sim 0.1$ throughout the first 120 days 
suggests the emission mechanism to be that of free-free emission. 
\item V612 Sct shows anti-correlation between the radial velocity 
and optical brightness 
similar to V723 Cas, V5558 Sgr, and V1405 Cas. 
\item 
The radial velocity decreases toward the first peak and increases 
after that. This implies that a shock arises after optical peak
and, therefore, the shock itself does not cause the optical peak
and mass ejection. 
\item The peak to peak time in the large amplitude variation (multi-peak)
phase suggests some regulation mechanism that weakly
relates to the dynamical timescale
of the WD envelope with a redgiant size, and possibly to the energy input
rate by the companion motion in the WD envelope. 
\end{enumerate}

\begin{acknowledgments}
We are grateful to the anonymous referee for useful comments that
improved the manuscript.
We acknowledge with thanks the variable star observations
from the AAVSO International Database contributed by
observers worldwide and used in this research.
\end{acknowledgments}

\facilities{AAVSO}




\end{document}